# Exposure of Virtual Asset Service Providers to Quantum Cryptanalysis: A Comparative Analysis with the Banking System and Public Blockchains in Brazil and the United States

Luciano Juvinski[a]
luciano.silva@duke.edu

December 2, 2026

[a] *Duke University Pratt School of Engineering, 305 Teer Engineering Building, Box 90271, Durham, NC 27708, USA*

**Abstract**

This paper examines the risk that quantum computing poses to public-key cryptography from the perspective of virtual asset service providers, or VASPs, in Brazil and the United States. It argues that, in the face of this risk, these providers have more in common with banks than with the public blockchains where their assets live. Like banks, they operate under prudential supervision, concentrate the migration decision in a single organization, protect keys in their own infrastructure, and can migrate all client assets in a coordinated way. Public blockchains, on the other hand, expose keys permanently and depend on distributed governance and on the individual action of millions of users. The paper compares the three exposure profiles, gathers recent estimates of exposed keys in Bitcoin, Ethereum, and Solana, and analyzes cases such as Anchorage Digital, DTCC, Núclea, Parfin, and Liqi. It finds that the remaining exposure is concentrated in native crypto assets held in custody, which follow the upgrade schedule of each protocol, while tokenized assets with off-chain ownership records can be reconciled even after a severe event.

## 1 Introduction

The breaking of today's most widely used public-key cryptography, RSA and elliptic curve cryptography, is seen by a large part of the industry as a matter of time. The source of this threat is quantum computing: Shor's algorithm, running on a fault-tolerant quantum computer of sufficient size, would allow an attacker to derive a private key from its public key.

Virtual asset service providers, a category that includes exchanges, custodians, and brokers, are usually associated with the world of public blockchains, because the assets they hold circulate on these networks. This paper proposes a different reading. In terms of their ability to respond to a cryptographic break, VASPs resemble banks: they are regulated organizations with centralized governance, their own key infrastructure, and direct responsibility for client assets. This similarity defines both the advantages of VASPs and the specific point where they remain exposed.

The paper is organized as follows. Section 2 reviews the literature. Section 3 describes the threat. Section 4 presents the exposure profile of banks and Section 5 that of public blockchains. Section 6 develops the central argument by comparing VASPs to these two profiles. Section 7 covers the asset layer, where VASPs inherit the risk of public networks, and Section 8 proposes a preparation agenda. Section 9 concludes.

# 2 Literature Review

The literature relevant to this paper falls into three lines of research: resource estimates for quantum attacks, models for planning the migration, and studies on blockchains.

## 2.1 Resource Estimates for Quantum Attacks

The starting point is the work of Shor [1994], who showed that a quantum computer can efficiently solve integer factoring and the discrete logarithm, the problems behind RSA and elliptic curve cryptography. Since then, a line of research has focused on estimating the size of the machine needed to run this attack in practice, and the estimates keep falling. Gidney and Ekerå [2021] estimated that a 2048-bit RSA integer could be factored in eight hours by a computer with 20 million noisy physical qubits. Gidney [2025] reduced this requirement to fewer than one million noisy qubits, with a running time of less than one week, under the same hardware assumptions.

For the elliptic curves used in blockchains, Babbush et al. [2026] presented new estimates in 2026 for the 256-bit discrete logarithm problem on the secp256k1 curve, the basis of Bitcoin and Ethereum signatures. The authors estimate that the attack could run in a few minutes on a superconducting machine with fewer than 500,000 physical qubits, and they identify systemic risks related to smart contracts, proof-of-stake consensus, and data availability mechanisms. The paper ends by urging cryptocurrency communities to start migrating to post-quantum cryptography without delay.

## 2.2 Migration Planning

Mosca [2018] proposed the most cited model for deciding when to migrate. In this model, x is the time that information must remain secure, y is the time needed to migrate the systems, and z is the time until a capable quantum computer exists. When x + y is greater than z, the problem already exists today, because information protected now will be exposed before the end of its useful life. The model explains why the TLS migration started before capable machines exist and why systems with long migration times, such as public blockchains, face greater urgency.

The technical basis for this migration was set in 2024, when NIST published its first post-quantum cryptography standards, including ML-KEM, the key encapsulation mechanism used in the hybrid TLS key exchange [National Institute of Standards and Technology, 2024]. Section 4 describes how browser and operating system vendors adopted these standards.

## 2.3 Studies on Blockchains

Aggarwal et al. [2018] carried out one of the first broad analyses of Bitcoin's vulnerability. They concluded that proof of work, which is based on hashing, resists quantum speedups well, while the elliptic curve signature scheme is far more exposed, and they reviewed candidate post-quantum signature schemes for blockchain applications. Pont et al. [2024] measured the operational cost of the migration, estimating a lower bound of about 76 days of block space to move all Bitcoin UTXOs to safe formats. Mallick et al. [2025] systematized the effects of the post-quantum transition on the performance and security of different blockchains, showing that larger signatures and the computational cost of the new algorithms can have significant consequences for these applications. For permissioned networks, Holcomb et al. [2020] demonstrated with PQFabric a live migration of Hyperledger Fabric to hybrid post-quantum signatures.

## 2.4 Position of This Paper

The literature concentrates on two poles: the communication infrastructure, where a few vendors drive the migration, and blockchain protocols, where the migration depends on distributed governance and on the action of each holder. The regulated intermediaries that operate between these poles appear mostly in market reports, such as Glassnode's measurements of exchange exposure [Glassnode, 2026], and in documents from the institutions themselves, such as Anchorage Digital's post-quantum strategy [Anchorage Digital, 2026]. This paper contributes by treating VASPs as a subject of analysis in their own right and by proposing a framework that places them closer to the banking risk profile.

# 3 The Threat

Shor's algorithm breaks the public-key schemes used both in traditional financial infrastructure and in blockchains: RSA, elliptic curve key exchange, and ECDSA, Schnorr, and Ed25519 signatures. Artificial intelligence models and the growth of GPU capacity act on a different front, speeding up attacks such as cracking hashes of weak passwords.

The threat takes two forms. In encrypted communication, the main model is harvest now, decrypt later: an attacker records traffic today and decrypts it once a capable quantum computer is available [Apple, 2025b]. In blockchains, transactions are public by design, and the threat is signature forgery: anyone who derives the private key from an already revealed public key can move the corresponding funds. This second model can be described as expose now, forge later.

# 4 The Exposure Profile of Banks

In the banking system, the main short-term quantum risk lies in communication in transit. Access to banking websites and apps uses the TLS protocol, which relies on public-key cryptography to set up the session key.

This layer is centralized and quick to update, and the migration is already under way. The hybrid key exchange X25519MLKEM768, which combines the classical X25519 elliptic curve with the NIST-standardized ML-KEM algorithm, is enabled by default in Chrome since version 131, and therefore in Edge and other Chromium-based browsers, and in desktop Firefox since version 132 [Cloudflare, 2026]. In iOS 26 and macOS Tahoe 26, TLS connections now automatically advertise support for hybrid key exchange in TLS 1.3, which covers Safari and apps that use Apple's native networking libraries [Apple, 2025a,b].

Updating the clients solves only part of the problem. The protection is negotiated only when the institution's server, load balancer, or CDN also accepts the hybrid scheme; otherwise, the connection falls back to the classical key exchange [Apple, 2025a]. The update protects connections made from that point on, and sessions captured earlier remain vulnerable. The certificates that prove the server's identity still use RSA or elliptic curves [Cloudflare, 2026], which is less urgent, since a signature only needs to hold at the moment of the connection. Beyond the client channel, the institution relies on public-key cryptography in digital certificates, interbank message signing, hardware security modules, tokens, and passkeys, and this part requires its own migration projects.

When good practices are followed, client passwords are stored as hashes, produced by algorithms such as bcrypt, Argon2, or scrypt combined with a salt. Hash functions are symmetric primitives, outside the reach of Shor's algorithm; against them, the best quantum tool is Grover's algorithm, which offers only a quadratic gain that can be offset with larger parameters [Helius, 2026]. The main risks for passwords remain phishing, malware, reuse, and weak passwords.

Three features define this profile: a single organization decides when to migrate, sensitive keys stay in private infrastructure, and the institution carries out the migration on behalf of all its clients.

# 5 The Exposure Profile of Public Blockchains

The main challenge for public blockchains is migrating balances. Each holder must move their funds to a new address format, and each move is a transaction that competes for block space with normal network use. Funds in lost or inactive wallets tend to stay in vulnerable formats. A blockchain's capacity to absorb this migration depends on two parameters: the time between blocks and the number of transactions that fit in each block.

In Bitcoin, the protocol adjusts mining difficulty to produce on average one block every ten minutes, about 144 blocks per day. In 2026, each block carried on average between 3,500 and 5,000 transactions [YCharts, 2026; Crypto Briefing, 2026], which limits the network to between roughly 500,000 and 750,000 transactions per day. The network holds more than 186 million UTXOs [CCN, 2026]. If each migration transaction moved a single UTXO and every block were used only for migration, it would take about 250 days. Transactions that combine several inputs shorten this time: Pont et al. [2024] calculated a lower bound of about 76 days with the full network capacity dedicated to migration, and about 305 days if migration used 25% of block space [**?**]. In any scenario, the order of magnitude is months.

In Ethereum, a block is produced every 12 seconds, about 7,200 per day. With the gas limit raised to 60 million per block [The Block, 2025] and an average close to 2.5 million transactions per day [**?**], each block carries on average about 350 transactions. In Solana, the time between blocks was reduced from 400 to about 200 milliseconds in October 2026 [Analytics Insight, 2026], and the network processes thousands of transactions per second [Bybit, 2026]. Tables 1 and 2 summarize these parameters and the current state of exposure; the estimated migration times for Ethereum and Solana are the author's approximations.

BIP-360 proposes a new output type, called Pay-to-Merkle-Root, which removes the Taproot key-path spend [Cointelegraph, 2026a]; BIP-361 remains a draft, with no activation schedule, and depends on BIP-360 [Lopp et al., 2026]. The Ethereum Foundation has committed to making the base layer post-quantum across the execution, consensus, and data layers by December 2029 [Ethereum Foundation, 2026; The Block, 2026]. In Solana, the Anza and Firedancer validator clients have implemented a test version of the Falcon signature scheme [Cointelegraph, 2026c].

This profile is the opposite of the banking one: the migration decision is distributed, keys are public and permanent, and the migration depends on the action of each holder.

**Table 1:** Network capacity and estimated migration time in a rush scenario

| Network | Time between blocks | Transactions per block | Volume to migrate | Estimated time in a full rush | Main note |
| --- | --- | --- | --- | --- | --- |
| Bitcoin | About 10 minutes; 144 blocks per day | 3,500 to 5,000 | More than 186 million UTXOs | About 76 days with 100% of blocks to about 10 months with 25% | Most severe bottleneck; also requires a soft fork to create the new format |
| Ethereum L1 | 12 seconds; 7,200 blocks per day | About 350 | Tens of millions of accounts | Weeks to a few months | Account abstraction may allow changing the signature without moving balances |
| Ethereum, L2s | Varies by network | Record of 31,000 transactions per second across L2s | Funds held on L2s | Days to a few weeks | L2s only ease the migration of funds already on them |
| Solana | About 200 milliseconds since October 2026 | Thousands of transactions per second across the network | All accounts, 100% exposure | Days, in theory | Post-quantum signatures are larger and reduce effective capacity |

Sources: YCharts [2026], Crypto Briefing [2026], CCN [2026], Pont et al. [2024], **?**, The Block [2025], **?**, Analytics Insight [2026], Bybit [2026], and the author's estimates.

**Table 2:** Exposure and protection status, end of 2026

| Network | Estimated exposure | Native post-quantum protection | Current status |
| --- | --- | --- | --- |
| Bitcoin | 6.0 to 6.9 million BTC, about 30% to 34% of supply | Proposed | Draft proposals: BIP-360, which creates the P2MR format, and BIP-361, which phases out legacy signatures |
| Ethereum | About 65% of ETH; 20.5 million ETH in the top 1,000 accounts | On the roadmap | Ethereum Foundation target: post-quantum L1 by December 2029 |
| Solana | 100% of regular accounts, since the address is the public key | In testing; optional solutions | Falcon in test implementation in the Anza and Firedancer clients; optional Winternitz Vault since 2025 |

Sources: Glassnode [2026], BeInCrypto [2026b], Cointelegraph [2026a], Decrypt [2026b], Lopp et al. [2026], Ethereum Foundation [2026], The Block [2026],

# 6 VASPs: A Banking Exposure Profile

VASPs reproduce, in four dimensions, the features that define the banking profile.

## 6.1 Prudential Supervision

In Brazil, VASPs are called *prestadoras de serviços de ativos virtuais*, or PSAVs. Central Bank Resolutions 519, 520, and 521, issued in November 2025, implemented Law 14,478/2022 and created the regime for authorizing, operating, and supervising these institutions [Chambers and Partners, 2025]. Since February 2, 2026, anyone providing virtual asset services in the country operates under Central Bank rules [RSM Brasil, 2026]. Resolution 520 defines a PSAV as an institution authorized by the Central Bank, requires a risk management and cybersecurity structure that includes incident response, and makes proof of reserves mandatory [RSM Brasil, 2026]. In 2026, the Central Bank extended to PSAVs rules that already applied to financial institutions, including cybersecurity, cloud and third-party contracting, internal audit, and internal controls [Capital Aberto, 2026].

In the United States, Anchorage Digital operates as the country's first federally chartered digital asset bank [Anchorage Digital, 2026]. In both markets, therefore, the regulated VASP is subject to the same kind of cybersecurity requirements that guide the post-quantum migration of banks.

## 6.2 A Banking Attack Surface

Much of a VASP's attack surface is the same as a bank's: websites and apps protected by TLS, APIs, client credentials stored as hashes, communication with partners, and hardware security modules. The mitigations described in Section 4 apply in full. Anchorage Digital, for example, has already deployed quantum-resistant TLS across its internal systems [Anchorage Digital, 2026; Quantum Computing Report, 2026].

## 6.3 Centralized Migration Decision

In a VASP, as in a bank, a single organization decides when and how to migrate. As a custodian, the VASP can move the assets of all its clients to new signature schemes at once, without relying on each holder to act. Address hygiene, reserve management, and migration planning are tools entirely under its control [Glassnode, 2026].

The custody architecture strengthens this capability. Anchorage Digital uses an HSM-based architecture that allows cryptographic algorithms to be replaced through firmware updates, without rebuilding systems, so it can adopt new signatures as soon as networks support them; the institution has also proposed the Post-Quantum Turnstile, a mechanism based on STARK zero-knowledge proofs to migrate legacy accounts to post-quantum keys [Anchorage Digital, 2026; Quantum Computing Report, 2026].

## 6.4 Permissioned Infrastructure and Smart Accounts

Part of the institutional digital asset ecosystem runs on permissioned networks, which bring banking logic into the ledger itself. In these networks, operators are few, identified, and bound by contract; public keys are visible only to participants; all holders have gone through identity checks; and the operator can reissue or reallocate assets. Cryptographic agility has already been demonstrated: the PQFabric academic project performed a live migration of Hyperledger Fabric to hybrid post-quantum signatures [Holcomb et al., 2020], and a pilot on the Canton Network is testing whether institutions can use and switch between multiple signature schemes [Cointelegraph, 2026b]. These networks use the same elliptic curves as public networks by default, and centralized governance makes the replacement faster to carry out.

In the United States, DTCC chose the Canton Network, a permissioned network where only authorized participants transact with each other, to tokenize U.S. Treasury securities held at DTC [DTCC, 2025; CoinMarketCap, 2025]. DTCC became co-chair of the Canton Foundation, alongside Euroclear, which concentrates the upgrade decision in a few identified institutions [Ledger Insights, 2025], and the securities remain recorded on DTCC's centralized ledger, with the tokens representing ownership rights [CoinMarketCap, 2025].

In Brazil, Núclea, formerly CIP, operates Núclea Chain, its own permissioned and highly private blockchain network, used among other purposes to tokenize card receivables [Startupi, 2026; **?**; **?**]. A single market infrastructure operator can decide on and carry out the replacement of algorithms. Parfin, which provided blockchain technology for Núclea's infrastructure [**?**], develops Rayls, an EVM-compatible blockchain that combines a public network with identified participants and private permissioned networks, where each institution runs its own Privacy Node [The Block, 2024; Dfns, 2026]. The private layer keeps institutional governance, and the public EVM-compatible layer follows the elliptic curve migration of the Ethereum ecosystem.

In Ethereum, smart accounts based on the ERC-4337 standard bring even the public layer closer to this model. They can adopt post-quantum signatures such as Falcon with the current protocol [Ethereum Research, ndb]; the Ethereum Foundation's Kohaku project demonstrated post-quantum protection for accounts at a cost of about US$ 0.07, also without a hard fork [Etherspot, 2026]; and another line of research makes each ECDSA key single-use, replacing the signer at every transaction while the account address stays the same [Ethereum Research, nda]. A VASP that holds assets in smart accounts can therefore change the signature scheme on its own decision.

Table 3 summarizes the comparison among the three profiles.

**Table 3:** Comparison of exposure profiles to a cryptographic break

| Dimension | Banks | Regulated VASPs | Public blockchains, direct user |
| --- | --- | --- | --- |
| Supervision | Prudential, with cybersecurity requirements | Prudential, with cybersecurity requirements in Brazil and the U.S. | Distributed protocol governance |
| Who decides the migration | The institution | The institution | Developers, miners or validators, and each holder |
| Who carries out the migration | The institution, for all clients | The institution, for all clients | Each holder, individually |
| Key visibility | Private | Private in the infrastructure; public in the asset layer | Public and permanent once exposed |
| Assets with no active holder | Handled by the institution | Handled by the institution | Remain in vulnerable formats |
| External dependency | Browser and HSM vendors | Each protocol's schedule for the asset layer | The protocol's own schedule |

Source: prepared by the author based on Sections 4 to 6.

# 7 The Asset Layer: Where VASPs Inherit the Risk of Public Networks

The only dimension in which VASPs come close to public blockchains is the asset layer. An exchange that holds BTC, ETH, or SOL keeps these assets on the networks where they exist, and each client's ownership record is kept in the company's internal database. Custody schemes such as MPC and HSM protect the private key against conventional theft, and the final signature is still ECDSA or Ed25519, which Shor's algorithm can break. The full migration of this layer follows the schedule of each protocol described in Section 5.

The data show that this layer concentrates the sector's exposure. According to Glassnode, about 1.66 million exposed BTC are linked to exchanges, roughly 40% of all operational exposure, and about half of the BTC held by identified exchanges has a visible public key, compared with less than 30% outside them [Glassnode, 2026; CryptoSlate, 2026]. The variation across platforms confirms that this exposure comes from operational practices: Coinbase shows about 5% exposure, while Binance and Bitfinex show much higher rates [Decrypt, 2026a].

The case of Liqi illustrates tokenization directly on a public network. The company issues its tokens on the XDC Network, a public blockchain designed for enterprise use, with about US$ 835 million tokenized in 386 series and 378 smart contracts deployed on mainnet [BeInCrypto, 2026a]. In this model, the speed of the fix depends on the XDC roadmap and on the company's ability to migrate the contracts and keys it manages.

Even in this layer, the VASP keeps the banking advantage of carrying out the migration on behalf of all clients. The inherited exposure is therefore a matter of schedule: the VASP may be ready, and completing the migration depends on the protocol making the new signature scheme available.

# 8 Preparation Agenda

The intermediate position of VASPs suggests an agenda that combines banking practices with actions specific to the asset layer:

1. A cryptographic inventory of every point that depends on public keys, including TLS, APIs, HSMs, partner signatures, and on-chain wallets.

2. Adoption of hybrid post-quantum TLS on servers, load balancers, and CDNs, completing the protection already offered by browsers and operating systems.

3. Cryptographic agility in custody, with HSMs and MPC schemes that can add new algorithms through updates.

4. Address hygiene, ending address reuse and consolidating reserves in formats that keep the public key hidden until spending.

5. Use of smart accounts where the protocol allows, so the signature scheme can be changed on the institution's own decision.

6. A migration plan ready to run as soon as each protocol makes post-quantum signatures available, prioritizing the assets with the highest value and exposure.

7. Keeping the proof of reserves intact, as required in Brazil by Central Bank Resolution 520 [RSM Brasil, 2026], during and after the key migration.

# 9 Conclusion

The breaking of public-key cryptography hits VASPs on three fronts, and on two of them the outcome is already clear. Communication will be protected by the same wave of updates that protects banks. Tokenized assets with identified holders, such as RWAs, rely on off-chain records that make it possible to reconcile ownership and reissue tokens even after a severe event, the same principle that led DTCC to keep securities on its centralized ledger.

The real exposure is concentrated on a single front: native crypto assets, such as BTC and ETH, whose ownership exists only on the blockchain. Here, centralized balances give VASPs a decisive advantage in a planned migration and lose all their value in an early break, when the risk becomes equal to that of any Bitcoin holder.

The quantum risk of VASPs is lower than the risk usually associated with the crypto sector, and it is concentrated where the private key is the only proof of ownership. Where an off-chain record exists, recovery is possible. Where the key is the only proof of ownership, the only defense is to migrate before the break.